\documentclass[11pt,letterpaper]{article}
\usepackage[T1]{fontenc}
\usepackage[utf8]{inputenc}
\usepackage[margin=1in]{geometry}
\usepackage{amsmath}
\usepackage{newtxtext,newtxmath}
\usepackage[noblocks]{authblk}
\usepackage[title]{appendix}
\usepackage{graphicx,xcolor}
\usepackage{booktabs,tabularx}
\usepackage{tikz}
\usetikzlibrary{arrows.meta,positioning,calc,shapes.geometric}
\usepackage{placeins,float}
\usepackage{caption}
\usepackage[authoryear,square,comma]{natbib}
\usepackage{hyperref}

\hypersetup{
  colorlinks=true,citecolor=blue,linkcolor=blue,urlcolor=blue,
  pdftitle={Agentic Orchestration of Hybrid Physics--Machine Learning Solvers for Periodic Wake Flows},
  pdfauthor={Junoh Jung, Riccardo Balin, Emil Constantinescu},
  pdfsubject={Online temporal correction and diagnostic-based LLM tuning}
}
\providecommand{\doi}[1]{\url{https://doi.org/#1}}
\numberwithin{equation}{section}
\renewenvironment{abstract}
{\begin{quote}
\noindent\rule{\linewidth}{0.5pt}\par
\noindent\textbf{\abstractname.}\enspace\ignorespaces}
{\par\medskip\noindent\rule{\linewidth}{0.5pt}
\end{quote}}

\title{\bfseries Agentic Orchestration of Hybrid Physics-Machine Learning Solvers for Periodic Wake Flows}
\author[1]{\bfseries Junoh Jung\thanks{Corresponding author. Email: \href{mailto:jjung@anl.gov}{jjung@anl.gov}.}}
\author[2]{\bfseries Riccardo Balin}
\author[1]{\bfseries Emil Constantinescu}
\affil[1]{Mathematics and Computer Science Division, Argonne National Laboratory, Lemont, Illinois 60439, USA}
\affil[2]{Leadership Computing Facility Division, Argonne National Laboratory, Lemont, Illinois 60439, USA\vspace{-1cm}}
\date{}

\begin{document}
\maketitle

\begin{abstract}
We present a hybrid physics–machine learning framework that uses agentic orchestration for accurate long-term time integration of two-dimensional periodic wake flows past a cylinder. In these flows, a hybrid solver can reproduce the dominant structure of the wake but suffers from large errors in long-horizon trajectories due to a small shedding-frequency discrepancy. We propose a multifidelity workflow with two solver modes on the same mesh: a low-order hybrid mode with neural correction (Mode A) and a high-order mode without neural correction (Mode B). During the online forward run, we use a short interval of Mode B to estimate a target frequency. Using this target and the numerical diagnostics, we apply a persistent predictor-scale adjustment to reduce subsequent phase drift and temporary scale adjustments to reduce the accumulated cycle lag. A large language model (LLM) proposes orchestration settings and then revises them in response to diagnostic feedback. We select the candidate using a fixed diagnostic score. We evaluate the framework at Reynolds numbers $Re=100$, $200$, and $300$, using $Re=100$ for initial method development. In the LLM-based searches at all three Reynolds numbers, candidate and online action selection use neither the stored reference trajectory nor its error. At $Re=100$, $200$, and $300$, the median mean relative velocity errors for configurations tuned by one of the best-performing LLMs in the main comparison (Large-1) are $0.042$, $0.089$, and $0.138$, respectively, compared to $0.383$, $0.461$, and $0.567$ for accelerated-only integration. The selected runs use one high-order interval covering $6.25\%$ of the total simulated time. The component comparison shows that persistent adjustment can correct the frequency while accumulated lag remains, and that adding temporary lag compensation reduces the error in the two tested configurations.

\end{abstract}

\section{Introduction}\label{sec:introduction}
Hybrid physics--machine learning (ML) solvers use an inexpensive numerical discretization along with learned corrections to reduce simulation cost~\citep{bar2019learning,kochkov2021machine}. The usefulness of these solvers depends on whether their improved predictions remain reliable over long simulations, since neural corrections typically augment unresolved dynamics in space and time over a short horizon. Solver-in-the-loop training evaluates successive solver steps during training and can improve long-term predictions~\citep{um2020solver} by accounting for accumulated errors. Training noise and temporal downsampling can also improve rollout stability~\citep{stachenfeld2021learned}. However, even a small persistent error can eventually cause a large trajectory error while the simulation remains numerically stable.

In periodic problems, a hybrid solver can reproduce the amplitude and spatial pattern of the dominant structure but predict a slightly different frequency. The cycle offset relative to the reference then grows over time, even when the simulation remains numerically stable. Previous approaches address related issues through model coordination and temporal alignment. Multifidelity methods combine models with different accuracy and cost~\citep{peherstorfer2018survey}, and adaptive learning of effective dynamics (AdaLED) alternates between a numerical solver and an adaptively trained surrogate using online validation~\citep{kicic2023adaptive}. For oscillatory flows, time rescaling has been used to reconstruct direct numerical simulation data~\citep{sengupta2018timescaling}. Period normalization with phase control and asynchronous integration align flow realizations with uncertain inputs~\citep{schick2014newton,bonnaire2021asynchronous}, while multiscale Parareal methods use short fine trajectories to align coarse and fine phases~\citep{ariel2016parareal}. Related approaches for learned flow models include post hoc realignment in a latent space~\citep{samanta2026phase} and phase steering of fixed graph-based surrogates~\citep{hu2026steering}.

This study is based on our hybrid physics--ML frameworks for finite-element and spectral-element solvers. \citet{kang2023subgridnode,kang2025differentiabledg} developed neural ordinary differential equation corrections and differentiable discontinuous Galerkin solvers with learned source terms. \citet{jung2026learning} introduced learned weak-form operators for incompressible flow in Firedrake~\citep{FiredrakeUserManual}. In the spectral-element solver NekRS~\citep{Fischer2022NekRS}, neural terms based on neighboring elements are trained online in situ over successive solver steps using surrogate gradients~\citep{jung2026hybrid}. Diff-NekRS provides an exact discrete adjoint for the supported time-integration scheme and enables training over multiple time steps~\citep{jung2026diffnekrs}. Our physics-informed B-spline reconstruction (PI-BSR) framework~\citep{jung2027pibsr} complements these solvers with compact, continuously differentiable flow trajectories for storage and downstream analysis.

We use a learned weak-form correction for a low-order finite-element model of a confined cylinder wake~\citep{jung2026learning}. A large language model (LLM) proposes orchestration settings between candidate simulations and revises them using diagnostic feedback. Deterministic routines are used to estimate the flow frequencies, apply temporal corrections, and check the diagnostics of each completed block. A rule-based policy selects the solver actions during each simulation, and we use a fixed diagnostic score to select among the candidates.

For the diagnostic-based searches at $Re=100$, $200$, and $300$, \emph{reference-free} means that settings are proposed, actions are chosen, and candidates are selected without access to the stored target-case evaluation trajectory or its error. The runtime gate includes a nearest-snapshot diagnostic computed from the projected snapshots used to train the correction. The reference-informed runs, the fixed-setting transfer runs, and the $Re=100$ target-timestep runs were executed with the stored target-case trajectory as the snapshot bank (Appendix~\ref{app:reference-comparison}). No gate event occurred in any reported run. High-order simulation data are still used for training, initialization, and evaluation. Reference errors also inform configuration selection for the comparisons in Sec.~\ref{sec:transfer} and Appendix~\ref{app:reference-comparison} and the development of the diagnostic score in Sec.~\ref{sec:diagnostics}. The tuning prompts at $Re=200$ and $300$ also include prior information about $Re=100$.

This paper makes three contributions:
\begin{enumerate}
\item We develop online temporal correction for a hybrid physics–ML framework, using persistent predictor-scale adjustment and temporary lag compensation with a frequency target from a short high-order interval.

\item We present agentic orchestration in which an LLM proposes and revises settings between candidate simulations using diagnostic feedback at $Re=100$, $200$, and $300$. In these searches, rule-based execution and selection using a fixed diagnostic score do not access the stored target-case evaluation trajectory or its error.
\item We evaluate accuracy, estimated efficiency, and diagnostic limitations for periodic cylinder wakes at $Re=100$, $200$, and $300$, with a component comparison using fixed configurations at $Re=200$ and $300$.
\end{enumerate}

This paper is organized as follows. First, in Section~\ref{sec:simulationsetting}, we define the flow problem and evaluation quantities. Next, Section~\ref{sec:Method} presents the method for online temporal correction and diagnostic-based LLM tuning. In Section~\ref{sec:results}, we report the main results, followed by the conclusions in Section~\ref{sec:Conclusion}. The appendices provide resolution checks, reference-informed comparisons, and model-access details.

\section{Flow problem and evaluation}\label{sec:simulationsetting}
We consider two-dimensional flow past a cylinder in a channel at $Re=100$, $200$, and $300$. A neural correction is trained for each Reynolds number. We aim to keep the predicted trajectory close to a specified discrete high-order reference over a long simulation.

\subsection{Flow configuration and discrete reference}\label{sec:2d}

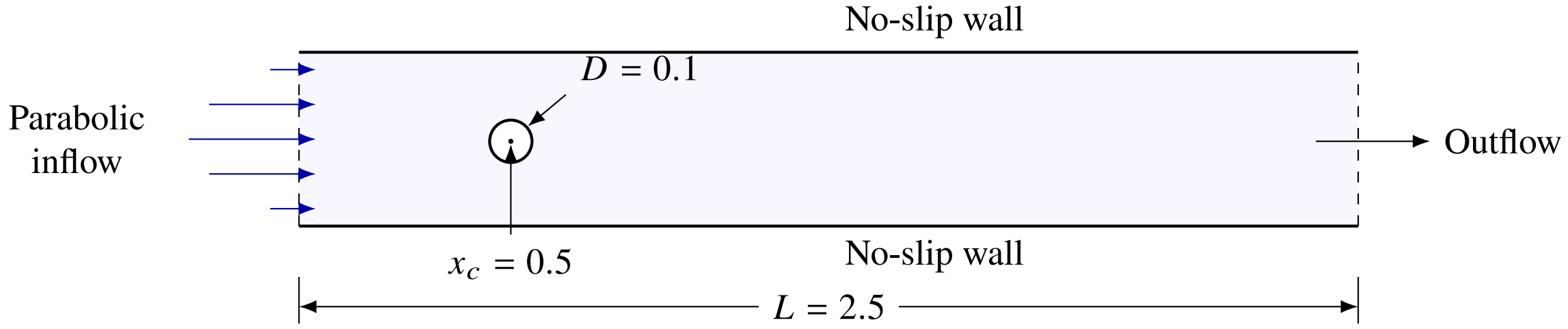
\begin{figure}[!htbp]
\centering
\begin{tikzpicture}[x=4.1cm,y=4.1cm,>=Latex,font=\small]
\fill[blue!3] (0,0) rectangle (2.5,.41);
\draw[thick] (0,0)--(2.5,0) (0,.41)--(2.5,.41);
\draw[dashed] (0,0)--(0,.41) (2.5,0)--(2.5,.41);
\draw[thick,fill=white] (.5,.2) circle (.05);
\fill (.5,.2) circle (.006);

\draw[->,blue!65!black] (-0.06800,0.041)--(.04,0.041);
\draw[->,blue!65!black] (-0.21200,0.123)--(.04,0.123);
\draw[->,blue!65!black] (-0.26000,0.205)--(.04,0.205);
\draw[->,blue!65!black] (-0.21200,0.287)--(.04,0.287);
\draw[->,blue!65!black] (-0.06800,0.369)--(.04,0.369);
\draw[->] (2.4,.2)--(2.67,.2);
\node[above] at (1.5,.41) {No-slip wall};
\node[below] at (1.5,0) {No-slip wall};
\node[align=center,anchor=east,text=black] at (-.33,.205) {Parabolic\\inflow};
\node[align=center,right] at (2.67,.2) {Outflow};
\draw[->] (.63,.31)--(.54,.235);
\node[above right] at (.63,.31) {$D=0.1$};
\draw[thin] (0,-.12)--(0,-.23) (2.5,-.12)--(2.5,-.23);
\draw[<->] (0,-.19)--node[fill=white] {$L=2.5$}(2.5,-.19);
\node[below] (xc-label) at (.5,-.02) {$x_c=0.5$};
\draw[->,thin,shorten >=0.8pt] (xc-label.north)--(.5,.2);
\end{tikzpicture}
\caption{Cylinder-wake configuration with channel height $H=0.41$ and cylinder center $(x_c,y_c)=(0.5,0.2)$.}
\label{Fig_cylin_grid}
\end{figure}

The domain is the channel $[0,2.5]\times[0,0.41]$ with a cylinder of radius $0.05$ centered at $(0.5,0.2)$, as shown in Fig.~\ref{Fig_cylin_grid}. The mesh contains $1{,}112$ triangles and approximates the cylinder with 28 straight boundary segments. It is the mesh used in the weak-form correction study~\citep{jung2026learning}, based on the channel-flow benchmark~\citep{hirschel_benchmark_1996}.

We solve the incompressible Navier--Stokes equations in Firedrake~\citep{FiredrakeUserManual},
\begin{equation}
\partial_t\mathbf u+(\mathbf u\cdot\nabla)\mathbf u-\nu\Delta\mathbf u+\nabla p=\mathbf f,
\qquad \nabla\cdot\mathbf u=0,
\end{equation}
where $\mathbf u=(u,v)$ is velocity, $p$ is pressure divided by the constant density, and $\nu$ is the kinematic viscosity. We impose no-slip conditions on the walls and cylinder and zero body force. On the outlet $\Gamma_{\mathrm{out}}$ with outward normal $\mathbf n$, the reference and Mode B use the natural condition $\nu\,\partial_{\mathbf n}\mathbf u-p\,\mathbf n=\mathbf 0$ of the weak form with the gradient viscous term. The Mode A outlet treatment is described in Sec.~\ref{sec:weakform}. The inlet profile is
\begin{equation}
u_{\mathrm{in}}(y)=\frac{4V_{\max}y(0.41-y)}{0.41^2},
\qquad v_{\mathrm{in}}(y)=0,
\qquad V_{\max}=1.5.
\end{equation}
The bulk speed is $U_b=2V_{\max}/3=1$. With diameter $D=0.1$, the Reynolds number is $Re=U_bD/\nu$.

We use Taylor--Hood velocity--pressure elements in Firedrake. In the velocity--pressure pair $P_k/P_{k-1}$, $P_k$ denotes continuous piecewise polynomials of degree $k$. The reference is a $P_6/P_5$ solution with timestep $0.005$, computed from a warm-start time $t_0$ until $t-t_0=230$ on the polygonal geometry. We assess the resolution of this discrete reference at $Re=100$ in Appendix~\ref{app:resolution}. We use this reference solution to compute the errors. Its shedding frequencies are approximately $2.95$, $3.12$, and $3.23$ cycles per time unit for the three Reynolds numbers. The Strouhal number is $St=f_HD/U_b=0.1f_H$, where $f_H$ denotes the stored reference frequency, with \(D=0.1\) and \(U_b=1\).

\subsection{Evaluation quantities}\label{sec:metrics}
The relative velocity error on $\Omega_{\mathrm{eval}}=\{\mathbf x\in\Omega:x\leq2\}$ is
\begin{equation}
e_u(t_n)=
\frac{\|\mathbf u_{\mathrm{test}}(t_n)-\Pi\mathbf u_{\mathrm{ref}}(t_n)\|_{L^2(\Omega_{\mathrm{eval}})}}
{\|\Pi\mathbf u_{\mathrm{ref}}(t_n)\|_{L^2(\Omega_{\mathrm{eval}})}}.
\label{eq:relerr}
\end{equation}
Here $\Pi$ projects the reference velocity into the low-order space. We use the mean over a specified interval,
\begin{equation}
\overline e_u=\frac{1}{N_{\mathrm{eval}}}
\sum_{t_{\mathrm{start}}\leq t_n\leq t_{\mathrm{end}}}e_u(t_n),
\label{eq:mmetric}
\end{equation}
where $N_{\mathrm{eval}}$ is the number of sampled time levels in the evaluation interval, with $[t_{\mathrm{start}},t_{\mathrm{end}}]=[60,80]$ unless stated otherwise. Endpoint errors, written as $e(t)=e_u(t)$, are secondary since temporal misalignment can make them oscillatory. These reference errors are used for evaluation and the reference-informed comparisons in Sec.~\ref{sec:transfer} and Appendix~\ref{app:reference-comparison}. These velocity errors are not used as inputs to diagnostic-based LLM tuning or random search.

\subsection{Timing drift}\label{sec:error-model}
For a settled periodic wake, the frequency mismatch $\Delta f=f_A-f_H$ produces an approximate cycle offset $\Delta f\,\tau_A$, where $\tau_A$ is time spent in unscaled Mode A. We use a dominant-harmonic approximation of the periodic wake, consistent with low-dimensional cylinder-wake models~\citep{noack2003hierarchy}. We assume that the reference and Mode A fluctuations have the same
spatial structure and amplitude and initially aligned phases. Averaging their squared difference over the fast shedding phase and
neglecting the cross term with the phase-independent discrepancy gives
\begin{equation}
e_{\mathrm{model}}(t)^2\approx e_b^2+
A^2\sin^2\!\left(\pi\Delta f\,\tau_A(t)\right),
\qquad
A\approx\frac{2U'_{\mathrm{rms}}}{U_{\mathrm{rms}}},
\label{eq:errlaw}
\end{equation}
where $U'_{\mathrm{rms}}$ and $U_{\mathrm{rms}}$ are the root-mean-square spatial $L^2$ norms over one shedding cycle of the dominant fluctuation and reference velocity, respectively. The model describes the slow contribution of phase drift and is
not a bound on the instantaneous velocity error. Here, $e_b$ represents the phase-independent discrepancy. A late decrease in $e_u$ can therefore indicate temporal realignment and does not by itself show a recovery of model accuracy.

\section{Method}\label{sec:Method}
We develop an online orchestration method for hybrid physics--ML flow solvers with fixed network parameters. The method builds on the finite-element and spectral-element frameworks in~\citep{kang2023subgridnode,kang2025differentiabledg,jung2026learning,jung2026hybrid,jung2026diffnekrs} and is evaluated here using the finite-element solver. Short high-order intervals provide frequency targets for persistent adjustment of the accelerated solver, while a bounded temporary adjustment reduces the accumulated lag, which is estimated from an initial phase anchor. The procedure operates within a single forward simulation whose runtime decisions do not require the stored evaluation trajectory for the target case or its error. We evaluate its accuracy and computational cost, as well as its automated configuration from solver diagnostics.

\subsection{Hybrid solver and solver modes}\label{sec:weakform}

Both solver modes use the same mesh described in Sec.~\ref{sec:2d}, with different polynomial orders. We use \emph{accelerated-only} to denote the baseline that runs Mode A with $s=1$, without high-order windows or temporal correction.

\begin{table}[!htbp]
\centering
\caption{Solver modes. Each nominal step advances the reported time by $\Delta t=0.01$.}
\label{tab:solver-modes}
\small
\begin{tabular}{@{}lll@{}}
\toprule
Feature & Mode A & Mode B\\
\midrule
Role & Accelerated evolution & Frequency estimation and recovery\\
Velocity--pressure pair & $P_2/P_1$ & $P_6/P_5$\\
Learned correction & Enabled, fixed $\theta$ & Disabled\\
Time integration & Nominal step $0.01$ & Two substeps of $0.005$\\
Predictor scale & $s$, initially 1 & Not used\\
\bottomrule
\end{tabular}
\end{table}

We use the learned weak-form correction~\citep{jung2026learning}. The model maps the low-order velocity to an advective correction $c_{\mathrm{adv},\theta}$, an additional viscosity $\nu_{t,\theta}\geq0$, and a grad-div coefficient $\gamma_\theta\geq0$. The velocity and pressure belong to finite-element spaces $V_h$ and $Q_h$, respectively. For $(\mathbf v_h,q_h)\in V_h\times Q_h$, the corrected weak form is
\begin{equation}
\begin{aligned}
(\partial_t\mathbf u_h,\mathbf v_h)_\Omega
&+\big((\nu+\nu_{t,\theta})\nabla\mathbf u_h,\nabla\mathbf v_h\big)_\Omega
+c_{\mathrm{skew}}\big((1+c_{\mathrm{adv},\theta})\mathbf u_{\mathrm{adv}};\mathbf u_h,\mathbf v_h\big)\\
&-(p_h,\nabla\cdot\mathbf v_h)_\Omega
+(q_h,\nabla\cdot\mathbf u_h)_\Omega
+\big(\gamma_\theta\nabla\cdot\mathbf u_h,\nabla\cdot\mathbf v_h\big)_\Omega
-\varepsilon_p(p_h,q_h)_\Omega=0.
\end{aligned}
\label{eq:NS-weakcorr}
\end{equation}
The notation $(\cdot,\cdot)_\Omega$ denotes the $L^2$ inner product, $\mathbf u_{\mathrm{adv}}$ is the discrete advecting velocity, and $\varepsilon_p\geq0$ is an optional pressure regularization. We use $\varepsilon_p=10^{-10}$ in the Mode A runs. The skew-symmetric convective form is
\begin{equation}
c_{\mathrm{skew}}(\mathbf a;\mathbf w,\mathbf v)
=\tfrac12\big[(\mathbf a\cdot\nabla\mathbf w,\mathbf v)_\Omega
-(\mathbf a\cdot\nabla\mathbf v,\mathbf w)_\Omega\big].
\label{eq:cskew}
\end{equation}
In Mode A and during training, we impose $p_h=0$ strongly on
$\Gamma_{\mathrm{out}}$, with $q_h=0$ there, and add no outlet
integral to Eq.~\eqref{eq:NS-weakcorr}.
Mode B and the reference use the convective form
$(\mathbf u\cdot\nabla\mathbf u,\mathbf v)_\Omega$, with no
pressure regularization or strong outlet pressure condition.
In the accelerated-only runs, the outlet flux exceeds the inlet
flux by approximately $4$--$7\%$ over $t=60$--$80$.

We train an MLP separately at $Re=100$, $200$, and $300$ using projected reference data over $t=27$--$29.2$ and short solver sequences with adjoint gradients. The learned parameters $\theta$ remain fixed during deployment.

At a mode change, we project velocity and pressure onto the receiving spaces. We define the number of nominal steps in a Mode A block by $K$ and the number in a Mode B window by $W$. We use $K=100$ and $W\in\{50,100,200,500\}$. Each Mode B window constitutes one block. The frequency-estimation window uses $W_{\mathrm{freq}}=500$ nominal steps. We will investigate adaptive selection of $K$ and $W$ in future work.

\subsection{Online temporal correction}\label{sec:audit}

We use a persistent scale adjustment to reduce the frequency mismatch and temporary bounded scale increments to reduce accumulated cycle lag. The persistent scale can be refined using subsequent Mode A data. After a compensation interval, Mode A returns to the persistent scale and a fresh fit assesses the remaining lag.

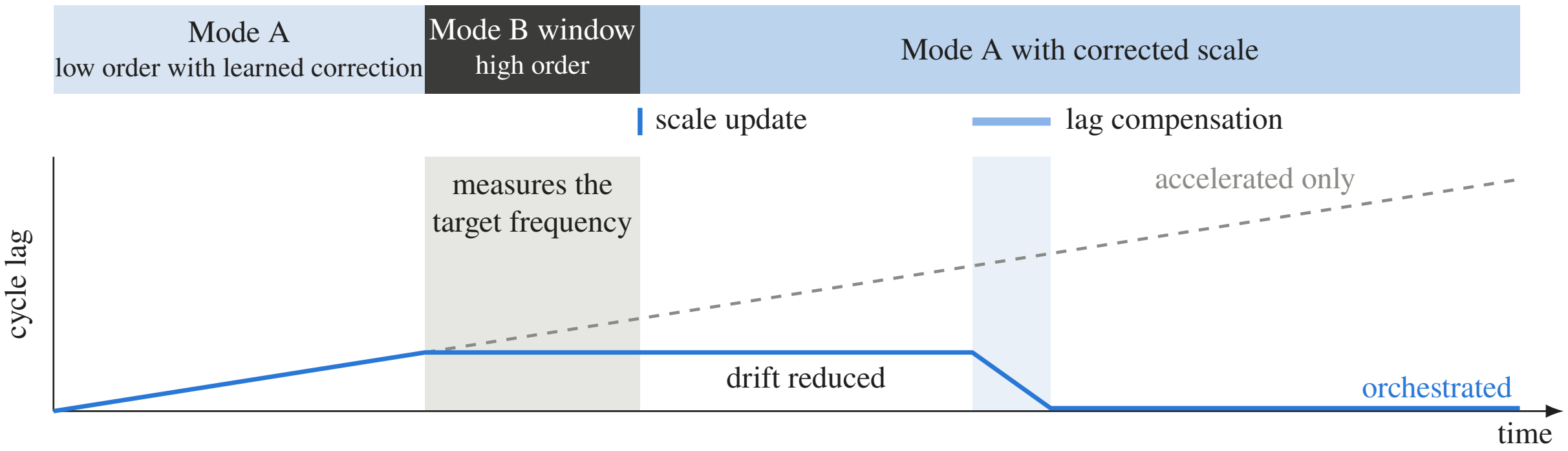
\begin{figure}[!htbp]
\centering
\definecolor{fgA}{HTML}{D9E4F2}
\definecolor{fgB}{HTML}{3B3B3A}
\definecolor{fgAc}{HTML}{BCD3EE}
\definecolor{fgInk}{HTML}{1F1F1E}
\definecolor{fgGray}{HTML}{8A8A86}
\definecolor{fgBlue}{HTML}{2A78D6}
\definecolor{fgBand}{HTML}{E6E6E3}
\begin{tikzpicture}[>=Latex,font=\footnotesize,text=fgInk]

\fill[fgBand] (3.8,-3.25) rectangle (6.0,-0.65);
\fill[fgA,opacity=0.55] (9.4,-3.25) rectangle (10.2,-0.65);

\fill[fgA] (0,0) rectangle (3.8,0.9);
\fill[fgB] (3.8,0) rectangle (6.0,0.9);
\fill[fgAc] (6.0,0) rectangle (15.0,0.9);
\node[align=center,inner sep=0pt] at (1.9,0.45) {Mode A\\[-1pt]{\scriptsize low order with learned correction}};
\node[text=white,align=center,inner sep=0pt] at (4.9,0.45) {Mode B window\\[-1pt]{\scriptsize high order}};
\node[align=center,inner sep=0pt] at (10.5,0.45) {Mode A with corrected scale};

\draw[fgBlue,line width=1.4pt] (6.0,-0.15)--(6.0,-0.43);
\node[anchor=west,inner sep=0pt] at (6.15,-0.29) {scale update};
\draw[fgBlue,opacity=0.55,line width=2.4pt] (9.4,-0.29)--(10.2,-0.29);
\node[anchor=west,inner sep=0pt] at (10.35,-0.29) {lag compensation};

\draw[->,fgInk,line width=0.5pt] (0,-3.25)--(15.45,-3.25) node[below left,inner sep=3pt] {time};
\draw[fgInk,line width=0.5pt] (0,-3.25)--(0,-0.65);
\node[rotate=90,anchor=south] at (-0.08,-1.95) {cycle lag};
\node[align=center,inner sep=0pt] at (4.9,-1.15) {measures the\\target frequency};
\draw[fgGray,line width=0.9pt,dashed] (3.8,-2.65)--(15.0,-0.88);
\node[text=fgGray,anchor=south east,inner sep=2pt] at (13.4,-1.12) {accelerated only};
\draw[fgBlue,line width=1.3pt,line join=round] (0,-3.25)--(3.8,-2.65)--(9.4,-2.65)--(10.2,-3.22)--(15.0,-3.22);
\node[anchor=north,inner sep=2pt] at (7.7,-2.72) {drift reduced};
\node[text=fgBlue,anchor=south east,inner sep=2pt] at (15.0,-3.19) {orchestrated};
\end{tikzpicture}
\caption{Temporal correction within one candidate simulation. A high-order window supplies a frequency target. A persistent scale adjustment reduces subsequent drift, and temporary lag compensation reduces the accumulated offset. The LLM proposes settings between candidate simulations. Each candidate uses the rule-based execution policy. The dashed curve denotes accelerated-only evolution.}
\label{fig:workflow}
\end{figure}

\begin{samepage}
\subsubsection{Frequency estimation and persistent adjustment}
After excluding the prescribed restart transient, we estimate the shedding frequency from the online lift coefficient by nonlinear least-squares fitting of a three-harmonic model with a linear trend~\citep{ramos2006multiharmonic},
\begin{equation}
C_L(t)\approx c_0+c_1t+
\sum_{k=1}^{3}\left[a_k\cos(2\pi kft)+b_k\sin(2\pi kft)\right].
\label{eq:lift_fit}
\end{equation}
\end{samepage}
The fitted $f$ is the fundamental frequency. The formal standard error quantifies fit precision but does not include discretization bias, restart effects, or phase-anchor uncertainty.

We apply the frequency update as follows.
\begin{enumerate}

\item Fit $\hat f_A$ from the Mode A lift data, excluding a prescribed initial interval after each start or restart.
\item Open a $W_{\mathrm{freq}}$-step high-order window after the Mode A estimate becomes valid and the scheduled start time has passed. Exclude the first time unit of this window and fit the remaining data to obtain $\hat f_B$.
\item Update the predictor scale using the bounded frequency ratio,
\begin{equation}
s^+=s\,\min\left\{1+c,\,
\max\left(1-c,\frac{\hat f_B}{\hat f_A}\right)\right\},
\qquad
\Delta t_{A,\mathrm{pred}}=s^+\Delta t.
\label{eq:calib}
\end{equation}
The positive parameter $c$ limits each relative scale update.
\item Refine the scale from subsequent Mode A data using the stored $\hat f_B$ as the target. A refinement requires at least nine time units of data, a relative frequency discrepancy above $2\times10^{-5}$, and an absolute discrepancy above twice the formal standard error.
\end{enumerate}

The high-order window and first scale adjustment constitute a frequency update. Mode A advances one nominal step with a single monolithic velocity--pressure solve. The coefficient fields of the learned correction are evaluated at $\mathbf u_h^n$, the advecting velocity is $\mathbf u_{\mathrm{adv}}=\mathbf u_h^n$, and the step reads
\begin{equation}
\begin{aligned}
 \Big(\frac{\mathbf u_h^{n+1}-\mathbf u_h^{n}}{s_n\Delta t},\mathbf v_h\Big)_\Omega
 &+\tfrac12\Big[\mathcal N_\theta(\mathbf u_h^n;\mathbf u_h^{n+1},\mathbf v_h)
               +\mathcal N_\theta(\mathbf u_h^n;\mathbf u_h^{n},\mathbf v_h)\Big]\\
 &-(p_h^{n+1},\nabla\cdot\mathbf v_h)_\Omega
  +(q_h,\nabla\cdot\mathbf u_h^{n+1})_\Omega
  -\varepsilon_p(p_h^{n+1},q_h)_\Omega=0,
\end{aligned}
\label{eq:modeA-step}
\end{equation}
where $\mathcal N_\theta(\mathbf a;\mathbf w,\mathbf v)
=\big((\nu+\nu_{t,\theta})\nabla\mathbf w,\nabla\mathbf v\big)_\Omega
+c_{\mathrm{skew}}\big((1+c_{\mathrm{adv},\theta})\mathbf a;\mathbf w,\mathbf v\big)
+\big(\gamma_\theta\nabla\cdot\mathbf w,\nabla\cdot\mathbf v\big)_\Omega$
collects the viscous, convective, and grad-div terms of Eq.~\eqref{eq:NS-weakcorr}. For a fixed incoming state $\mathbf u_h^n$, $s_n$ appears explicitly only in the discrete time derivative. The other terms retain their stated coefficients and averaging weights. The scale is constant over each block of $K=100$ steps. The step counter, reported time, and reference index follow the nominal timestep $\Delta t$, and Mode B is not scaled. The scale therefore changes the numerical evolution on a fixed output time grid and acts as a temporal model correction. During the prescribed hold interval after each start or restart, Mode A uses $s=1$. The fitted high-order target $\hat f_B$ is distinct from the frequency $f_H$ of the stored reference trajectory.

\subsubsection{Cycle-lag estimation and compensation}

We estimate the initial phase $\hat\varphi_0$ by extrapolating the fitted fundamental phase from the first three time units back to the simulation start $t_0$. The target phase is
\begin{equation}
\hat\varphi_H(t)=\hat\varphi_0+2\pi\hat f_B(t-t_0).
\label{eq:phase_anchor}
\end{equation}
At the center of the latest Mode A fitting window, the estimated cycle lag is $\phi=(\hat\varphi_H-\hat\varphi_A)/(2\pi)$, where $\hat\varphi_A$ is the fitted fundamental phase. Positive $\phi$ denotes a lag of Mode A. Since a fitted phase is defined modulo $2\pi$, the lag estimate also requires an integer cycle branch. The first estimate uses the predicted cycle branch, and later estimates maintain continuity. The estimate depends on the initial alignment, the accuracy of the phase anchor and frequency target, and, for the first estimate, the gain $g$ used to predict the cycle branch.

Temporary compensation applies a relative scale increment $\delta'$ for $n_{\mathrm{blk}}$ blocks,
\begin{equation}
n_{\mathrm{blk}}=\max\left(1,
\left\lceil\frac{|\phi|}{\hat f_B\,\min(\delta,\,g\,c)\,K\Delta t}\right\rceil\right),
\qquad
\delta'=\operatorname{clip}\!\left(\frac{\phi}{\hat f_B\,g\,n_{\mathrm{blk}}K\Delta t},-c,c\right),
\label{eq:phase_correction}
\end{equation}
where $g=\Delta\ln f_A/\Delta\ln s$ is the response gain of the Mode A frequency to the scale. It is estimated from two valid Mode A fits whose scales differ by at least $0.3\%$ and is clipped to $[0.3,1.5]$. We use $g=1$ until such an estimate is available. The parameter $\delta>0$ bounds the magnitude of the linearized relative frequency change, $|g\delta'|$. The block-count rule therefore limits $|\delta'|$ to $\min(\delta/g,c)$. In the two configurations of Sec.~\ref{sec:components}, the gains used for compensation are $0.82$--$0.86$ at $Re=200$ and $0.57$--$0.72$ at $Re=300$. Mode A uses $s(1+\delta')$ during compensation and then returns to $s$. A fresh fit after the compensation interval checks the remaining lag, and scale refinements are not evaluated during compensation. We correct lag magnitudes of at least $0.01$ cycles and permit at most three rounds after each persistent scale update.

\subsection{Diagnostic-based LLM tuning and rule-based execution}\label{sec:diagnostics}
For each candidate simulation, which uses one proposed configuration, we record the lift history, frequency estimates, cycle-lag estimates, and correction status. The execution policy also monitors the gate diagnostics defined below and the linear solver iteration counts.

The execution policy applies the gate to each Mode A block,
\begin{equation}
G_n=\max_j\frac{\eta_{j,n}}{\tau_j}.
\label{eq:gate}
\end{equation}
Here $\eta_{j,n}$ is the $j$th gate diagnostic at decision $n$, and $\tau_j$ is its threshold. For seven diagnostics, the thresholds are the gate multiplier $k$ times their maxima over the pilot interval of a nominal Mode A run with $s=1$. They are the CFL indicator, the normalized weak divergence, the relative distance of the velocity field to the nearest snapshot used to train the correction, the fractions of nodes at which each of the three learned coefficients is within $10\%$ of its bound, and the relative residual of the uncorrected momentum equation. Correction growth relative to its baseline and the nonlinear residual have fixed thresholds of $3$ and $10^{-5}$. If a solve does not advance the simulation, we enter the fail-safe state. For a completed Mode A block, a gate event $G_n\geq1$ or nonfinite diagnostic activates Mode B recovery. A corrupted block is rolled back to its starting checkpoint before recovery. Missing diagnostics are treated separately from nonfinite values.

Each candidate uses the same execution policy with its proposed settings. The first frequency-estimation window begins after the Mode A estimate becomes valid and the scheduled start time has passed. The estimates and update conditions in Sec.~\ref{sec:audit} determine subsequent scale refinements and lag compensation. Lag compensation requires the stored high-order frequency target and a lag estimate obtained after the frequency update. The policy applies the specified restart hold and restores the persistent scale after each temporary compensation interval. The hold ends at a 100-step block boundary once its prescribed duration has elapsed. The diagnostic checks govern recovery and do not provide an error bound or a general stability guarantee.
Each candidate schedules one high-order window. A budget limit on the Mode B fraction is checked only before that window, and recovery windows are not limited by it. No additional windows are scheduled.

We obtain diagnostic statistics from the first ten time units $t\leq10$ of an existing Mode A run and use them to tune the orchestration settings. Each tuning chain evaluates three candidate simulations. The LLM proposes an initial configuration and revises it after each of the first two candidates using diagnostic feedback. The six proposed settings are the gate multiplier $k$, the Mode A fitting exclusion interval, the scheduled high-order window start, the restart hold, and the update bounds $c$ and $\delta$. Unless stated otherwise, proposals are clipped to the ranges in Table~\ref{tab:search-ranges}. The window start is rounded to a multiple of 100 steps and the restart hold to a multiple of 50 steps. The tuned gate thresholds are $k$ times the maxima of the corresponding diagnostics over the pilot, and the other gate thresholds are fixed.

\begin{table}[!htbp]
\centering
\caption{Search ranges of the diagnostic-based tuning. Random search draws each setting uniformly from the same ranges.}
\label{tab:search-ranges}
\small
\begin{tabular}{@{}lc@{}}
\toprule
Setting & Range\\
\midrule
Gate multiplier $k$ & 1.5--6\\
Mode A fitting exclusion (time units) & 1--8\\
Scheduled window start (steps) & 300--2{,}000\\
Hold after restart (steps) & 0--1{,}000\\
Relative scale-change limit $c$ & 0.01--0.05\\
Temporary relative-frequency limit $\delta$ & 0.002--0.02\\
\bottomrule
\end{tabular}
\end{table}

We select the evaluated candidate with the lowest diagnostic score,
\begin{equation}
S=\overline{|\phi|}_{[t_{\mathrm{start}},t_{\mathrm{end}}]}
+0.01N_{\mathrm{corr}},
\label{eq:Sscore}
\end{equation}
where the first term is the arithmetic mean of $|\phi|$ over the lag estimates recorded at Mode A block ends with $60\leq t\leq80$. A lag estimate is recorded when a valid Mode A frequency fit is available and no lag compensation is active. Each estimate refers to the center of its fitting window, which precedes the recording time. The number of estimates therefore differs between candidates. $N_{\mathrm{corr}}$ counts the lag-compensation rounds planned over $0\leq t\leq80$, including a round that is still in progress or has not yet started at $t=80$. Rejected compensation requests are not counted. If no frequency update occurs, we set $S=1$. Otherwise, if no lag estimate is recorded in the interval, we assign $0.5$ to the first term and include the correction-count penalty.

Before the reported diagnostic-based searches, we performed a single preliminary comparison of $S$ with reference errors
from the available simulations at $Re=200$ and $300$. These simulations used the initial settings, reference-informed
candidate configurations, and settings transferred from $Re=100$ and evaluated at $Re=300$. We executed these simulations
using the rule-based policy. The comparison included no simulations at $Re=100$. We made no changes to the score's
functional form, penalty coefficient, or fallback values after this comparison and kept them fixed throughout the reported
searches. Candidate selection during these searches does not access the stored evaluation trajectory for the target case or its error.

\FloatBarrier
\section{Results}\label{sec:results}
We present results for temporal correction and diagnostic-based LLM tuning for periodic cylinder wakes at $Re=100$, $200$, and $300$. We first investigate temporal correction in the development case at $Re=100$ using settings selected through diagnostic-based LLM tuning. We then evaluate diagnostic-based tuning across LLMs at $Re=200$ and $300$ and compare the results with random search. Using selected configurations from this tuning study, we examine the effects of the temporal corrections. We then present velocity-error fields and estimated computational costs for the selected configurations. Finally, we apply the learned corrections at other Reynolds numbers without retraining.

All comparisons within a case start from the same initial state, obtained by projecting the high-order solution at the start of the selected reference window. The main simulations cover $t\in[0,80]$, while the target-timestep comparison at $Re=100$ in Appendix~\ref{app:reference-comparison} covers $t\in[0,200]$. Unless stated otherwise, Mode B advances each nominal step of $0.01$ with two substeps of $0.005$. Its nominal-step fraction is
\begin{equation}
\phi_B=\frac{N_B}{N_A+N_B},
\end{equation}
where $N_A$ and $N_B$ count nominal steps advanced in Modes A and B, respectively. Both Mode B substeps together count as one nominal step.

Accelerated-only integration provides a baseline for the combined effect of temporal correction and tuning. Reference-informed settings provide an additional comparison when reference-error feedback is available during configuration selection. We also use these settings for the target-timestep experiment in Appendix~\ref{app:reference-comparison}, which describes their selection, values, and evaluation targets. The main tuning results emphasize final errors after diagnostic-based selection.

For diagnostic-based tuning, we access the LLMs through Argonne's Argo Gateway API. Appendix~\ref{app:models} lists the models, reported settings, and prompt information.

\subsection{Temporal correction in the development case}\label{sec:retune}

We estimate $f_H$ and $f_A$ from the stored high-order reference and accelerated-only trajectories, respectively. Table~\ref{tab:frequencies} reports the resulting accelerated-only frequency biases. These small frequency biases can lead to substantial errors late in the simulation.

\begin{table}[!htbp]
\centering
\caption{Stored reference frequency $f_H$, accelerated-only
frequency $f_A$, and accelerated-only mean velocity error
over $t=60$--$80$.}
\label{tab:frequencies}
\small
\begin{tabular}{@{}lcccc@{}}
\toprule
$Re$ & $f_H$ & $f_A$ & $f_A/f_H-1$
& Accelerated-only $\overline e_u$\\
\midrule
100 & 2.95015 & 2.9386 & $-0.39\%$ & 0.383\\
200 & 3.11834 & 3.0484 & $-2.24\%$ & 0.461\\
300 & 3.23023 & 3.2072 & $-0.71\%$ & 0.567\\
\bottomrule
\end{tabular}
\end{table}

\begin{figure}[!htbp]
\centering
\includegraphics[width=.70\linewidth]{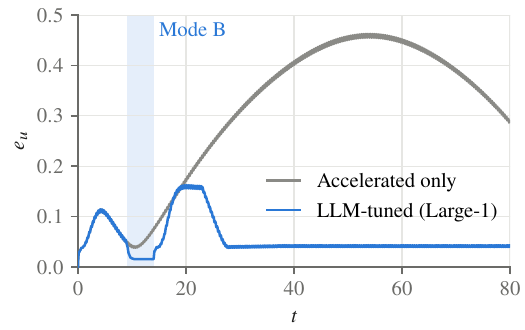}
\caption{Velocity error $e_u(t)$ at $Re=100$ for accelerated-only integration and the representative Large-1 run (chain~3, candidate~1). Shading marks the high-order interval at $t=9$--$14$.}
\label{fig:re100-tuning}
\end{figure}

We evaluate four Large-1 chains for the development case at $Re=100$, omitting both the supplied $Re=100$ settings and the frequency discrepancy described in Appendix~\ref{app:models} from their prompts. Each chain evaluates three candidate configurations, and the fixed diagnostic score $S$ selects the final candidate. The errors of the selected candidates over $t=60$--$80$ range from $0.041$ to $0.042$, with a median of $0.042$, compared with $0.383$ for accelerated-only integration. Each selected run uses one 500-step high-order interval over $T=80$, giving $\phi_B=0.0625$. Figure~\ref{fig:re100-tuning} compares the velocity-error histories of accelerated-only integration and one representative selected run.

The short interval of high-order simulation must provide an accurate target frequency for the prediction horizon. In the separate reference-informed timestep comparison in Appendix~\ref{app:reference-comparison}, a Mode B timestep of $0.01$ gives a target-frequency discrepancy of approximately $-0.24\%$ and a mean error of $0.455$ over $t=60$--$80$. With two substeps of $0.005$, the discrepancy is approximately $-0.003\%$ and the error is $0.041$. Temporal alignment also depends on the initial phase anchor and the subsequent Mode A response.

\subsection{Final errors from diagnostic-based tuning}\label{sec:tuning}

We next compare diagnostic-based LLM tuning with random search at $Re=200$ and $300$. The main comparison uses four reasoning-enabled models, four chains per model and target case, and a common 16,000-token output limit. Their system prompts include $Re=100$ settings described as hand-tuned, except the scale limit, and a prompt-provided Mode A frequency discrepancy for that case. The target-case reference trajectory and reference errors are not supplied to the tuning loop in these searches.

For comparison, we use uniform random search. It draws three configurations from the same ranges, uses the same score, and has four chains per target case. This provides a limited-budget comparison, but random search does not use the LLM's $Re=100$ prior or diagnostic feedback to propose settings. Small-1 without reasoning uses two chains per case, a 4,000-token output limit, and the same candidate history without the separate components of $S$. That comparison changes both the model and the feedback content, so it is not a controlled test of reasoning alone.

Table~\ref{tab:tuning-main} reports the final selected error after three candidate simulations. Large-1 yields median errors of $0.089$ and $0.138$ at $Re=200$ and $300$. The corresponding random-search medians are $0.176$ and $0.236$. Performance varies across models and chains. For example, one Large-1 chain and one Mid-1 chain at $Re=200$ end at $0.261$ and $0.228$, and Small-1 has a higher median error than random search in both cases. These results support the feasibility of diagnostic-based configuration in the tested cases and search budget, without establishing general superiority over other automatic optimization methods.

\begin{table}[!htbp]
\centering
\caption{Final selected mean velocity error after three candidates. Entries are median [range]. Each method has four chains per target case, except Small-1 with two. Each candidate uses the rule-based execution policy, and $S$ selects the final configuration.}
\label{tab:tuning-main}
\small
\begin{tabular}{@{}lcc@{}}
\toprule
Method & $Re=200$ & $Re=300$\\
\midrule
Large-1 & 0.089 [0.088--0.261] & 0.138 [0.133--0.219]\\
Mid-1 & 0.089 [0.088--0.228] & 0.171 [0.146--0.186]\\
Large-2 & 0.089 [0.089--0.095] & 0.204 [0.204--0.207]\\
Mid-2 & 0.095 [0.089--0.360] & 0.204 [0.204--0.206]\\
Random search & 0.176 [0.110--0.199] & 0.236 [0.207--0.348]\\
Small-1, no reasoning & 0.580 [0.550--0.610] & 0.406 [0.162--0.650]\\
\bottomrule
\end{tabular}
\end{table}

At $Re=200$, every chain satisfying the evaluation target in Appendix~\ref{app:reference-comparison} requires at least one revision. The diagnostic feedback identifies a high-order-to-Mode-A frequency ratio of approximately $1.023$ and a large accumulated lag. Relative to their first proposals, all 16 selected configurations of the four main models increase the temporary relative-frequency limit, 15 shorten the restart hold, and 10 open the high-order window earlier. These changes illustrate how diagnostic feedback guides the proposed settings.

\begin{figure}[!htbp]
\centering
\includegraphics[width=.82\linewidth]{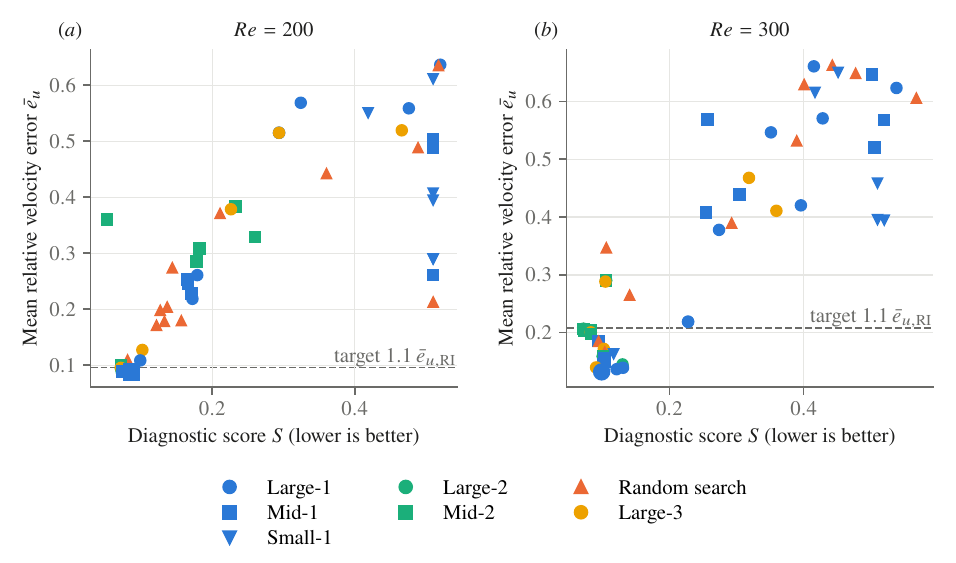}
\caption{Diagnostic score $S$ and mean relative velocity error
$\overline e_u$ for LLM and random-search candidates at
(\textit{a}) $Re=200$ and (\textit{b}) $Re=300$.
Dashed lines indicate the evaluation target in
Eq.~\eqref{eq:tuning-target}.
Reference errors and this target are used only for post-run
evaluation of these searches.}
\label{fig:score-main}
\end{figure}

Figure~\ref{fig:score-main} compares the diagnostic scores and reference errors of the reported LLM and random-search candidates at $Re=200$ and $300$. Lower scores generally correspond to lower errors, although the ordering is not exact. One Mid-2 chain at $Re=200$ selects a candidate with error $0.360$ although its third candidate has error $0.089$. In an additional Large-3 chain at $Re=300$, a candidate with error $0.172$ is evaluated, but the candidate with lower $S$ and error $0.201$ is selected. These cases illustrate the difference between proposing a useful candidate and selecting it using an imperfect diagnostic score.

We also compute the difference between the error of the $S$-selected candidate and the smallest error among the three candidates in its chain. The median difference is at most $0.045$ for Large-1, Mid-1, Large-2, and random search in each case. At $Re=200$, Mid-2 has a median difference of $0.000$ and a maximum of $0.271$, while Small-1 has a median of $0.239$. These differences are used only for post-simulation evaluation. They do not change the selected candidates, and a small difference does not imply that a chain proposed a low-error configuration.

The additional Large-3 study comprises four chains, with final errors $0.095$ and $0.088$ at $Re=200$ and $0.140$ and $0.201$ at $Re=300$. The development-case results in Sec.~\ref{sec:retune} and the Large-3 results are separate from the 32 main chains. Configuration-call latencies are 9--29~s for Large-1 and Mid-1 and 19--216~s for Large-2 and Mid-2.

\subsection{Effects of the temporal corrections}\label{sec:components}

\begin{figure}[!htb]
\centering
\begin{minipage}{\linewidth}
\captionsetup{type=table}
\centering
\caption{Effects of the temporal corrections on mean velocity error over $t=60$--$80$. Each entry is one deterministic run using the fixed configuration for that case. A0 uses accelerated-only integration, W adds the high-order window, P also applies persistent scale adjustment, and F also applies temporary lag compensation. These entries are not medians across configuration chains.}
\label{tab:components}
\small
\begin{tabular}{@{}lcccc@{}}
\toprule
$Re$ & A0 & W & P & F\\
\midrule
200 & 0.461 & 0.381 & 0.598 & 0.089\\
300 & 0.567 & 0.588 & 0.677 & 0.137\\
\bottomrule
\end{tabular}
\end{minipage}
\par\vspace{0.5\baselineskip}
\centering
\includegraphics[width=.99\linewidth]{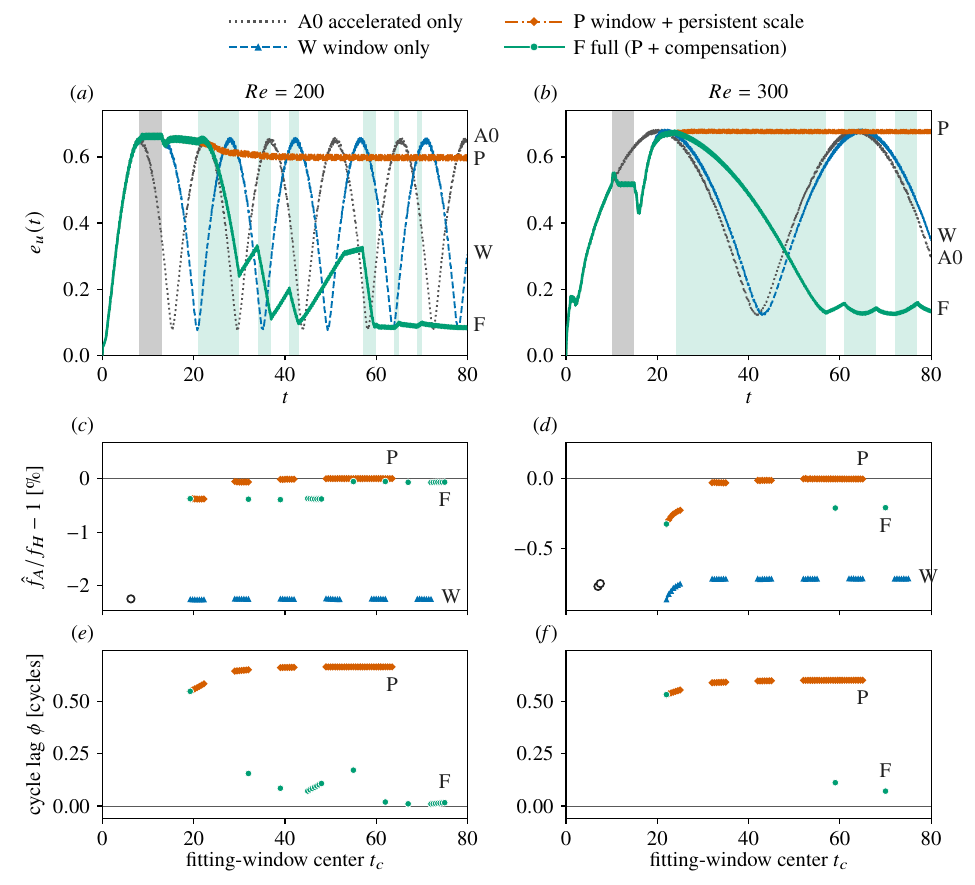}

\caption{Effects of temporal corrections at $Re=200$ (left)
and $300$ (right).
(\textit{a},\textit{b}) Velocity error $e_u(t)$.
Grey shading marks the Mode B window shared by W, P, and F,
and green shading marks lag compensation in F.
(\textit{c},\textit{d}) Relative frequency error
$\hat f_A/f_H-1$ (post-run evaluation only).
The open circle marks the fit before the window, common to all runs.
(\textit{e},\textit{f}) Controller-estimated cycle lag $\phi$,
positive when Mode A is behind.
Estimates are plotted at fitting-window centers $t_c$ and become
available at later audit times.
Fitting is paused during lag compensation in F.}
\label{fig:components}
\end{figure}

We investigate the effects of the temporal corrections using one selected Large-1 configuration at each of $Re=200$ and $300$ from the tuning study in Sec.~\ref{sec:tuning}. The candidates were selected by $S$ within their chains. For each Reynolds number, we rank the chains by their post-run mean velocity error and use the lower-numbered of the two middle-ranked chains. Their settings were fixed before this comparison. We compare accelerated-only integration (A0), one Mode B window followed by Mode A with $s=1$ (W), the same window with persistent scale adjustment and no lag compensation (P), and the full method (F). Each fixed configuration is executed deterministically without further LLM calls.

The runs have identical prefixes before the high-order window. W, P, and F share the window and fitted target $\hat f_B$, and P and F share the first persistent scale update. The same persistent-refinement rule is used in P and F, with later updates determined by each trajectory. The F runs reproduce the selected tuning trajectories over all 8,000 nominal steps. No gate events or failures occur in these comparisons.

Table~\ref{tab:components} and Fig.~\ref{fig:components}(\textit{a}--\textit{b}) show that the high-order window alone reduces the late-time mean error at $Re=200$ but increases it at $Re=300$. The Mode A frequency discrepancies remain approximately $-2.2\%$ and $-0.7\%$, respectively. Persistent adjustment brings the Mode A frequency close to the acquired target, but the estimated accumulated lags remain approximately $0.66$ and $0.60$ cycles. The corresponding mean errors are $0.598$ and $0.677$. Correcting the frequency therefore does not remove the lag accumulated before the update. With temporary lag compensation, the most recent lag estimates are approximately $0.02$ cycles at $Re=200$ and $0.07$ cycles at $Re=300$. The latter estimate precedes the final compensation interval. The corresponding mean velocity errors over $t=60$--$80$ are $0.089$ and $0.137$. These results show the benefit of adding lag compensation to the persistent controller in the two tested configurations.

We present valid frequency and cycle-lag estimates in Fig.~\ref{fig:components}(\textit{c}--\textit{f}) at their fitting-window centers. These estimates are obtained from fits performed at Mode A block boundaries. Gaps occur while sufficient data are collected after a fitting-window reset, during Mode B windows, and during lag compensation in F.

\subsection{Comparison with the accelerated-only hybrid solver}\label{sec:costresult}\label{sec:cost}

\begin{figure}[t]
\begin{minipage}{\linewidth}
\captionsetup{type=table}
\centering
\caption{Accuracy and estimated solver-cost ratios over $T=80$ on one core. Ratios use the estimated high-order-only cost and exclude $C_{\mathrm{overhead}}$ and training. Methods are not compared at equal accuracy. The selected candidate is one of the three candidates already included in the configuration cost.}
\label{tab:cost}
\footnotesize\setlength{\tabcolsep}{5pt}
\begin{tabular}{@{}lccccc@{}}
\toprule
& \multicolumn{2}{c}{Accelerated only}
& \multicolumn{3}{c}{Diagnostic-based LLM-tuned (Large-1)}\\
\cmidrule(lr){2-3}\cmidrule(lr){4-6}
$Re$ & $\overline e_u$ & \shortstack{Estimated\\cost ratio}
& $\overline e_u$ [range]
& \shortstack{Estimated cost ratio\\Selected run}
& \shortstack{Estimated cost ratio\\With configuration}\\
\midrule
100 & 0.383 & $148\times$ & 0.042 [0.041--0.042] & $13.7\times$ & $4.5\times$\\
200 & 0.461 & $155\times$ & 0.089 [0.088--0.261] & $13.9\times$ & $4.6\times$\\
300 & 0.567 & $169\times$ & 0.138 [0.133--0.219] & $14.0\times$ & $4.6\times$\\
\bottomrule
\end{tabular}
\end{minipage}
\end{figure}

Table~\ref{tab:cost} compares accelerated-only integration with the Large-1 configurations. Each selected candidate uses the rule-based execution policy and one 500-step high-order window, giving $\phi_B=0.0625$ over $T=80$. The median errors across chains at $Re=100$, $200$, and $300$ are $0.042$, $0.089$, and $0.138$, respectively, compared with $0.383$, $0.461$, and $0.567$ for accelerated-only integration. These reductions reflect the combined effects of temporal correction and tuning.

\begin{figure}[t]
\centering
\includegraphics[width=.99\linewidth]{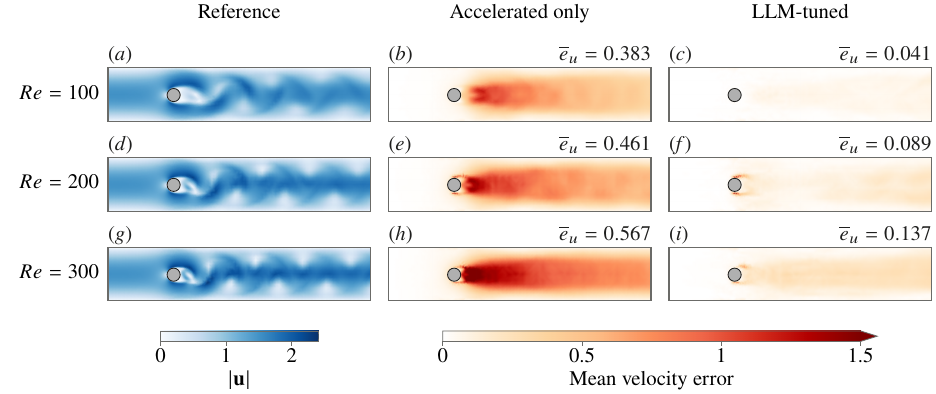}
\caption{Velocity magnitude $|\mathbf u|$ for the reference data at $t=80$ and mean pointwise velocity-error
magnitude over $t=60$--$80$ on $\Omega_{\mathrm{eval}}$,
with a common error color scale.
LLM-tuned panels (\textit{c},\textit{f},\textit{i}) show one of the
two middle-ranked Large-1 chains per case with rule-based execution.
Panel (\textit{i}) has $\overline e_u=0.137$, compared with the
four-chain median of $0.138$.}
\label{fig:errfield}
\end{figure}

Figure~\ref{fig:errfield} presents the corresponding velocity-error fields. For the LLM-tuned panels, we use one representative run per Reynolds number: chain~3 (candidate~1) at $Re=100$, chain~1 (candidate~3) at $Re=200$, and chain~1 (candidate~1) at $Re=300$. The corresponding settings $(k,\,t_{\mathrm{excl}},\,n_{\mathrm{start}},\,n_{\mathrm{hold}},\,c,\,\delta)$ are $(2.0,5,800,200,0.04,0.008)$, $(3.5,4.5,800,0,0.05,0.020)$, and $(3.0,5,1000,400,0.03,0.005)$, respectively. Here, $t_{\mathrm{excl}}$ is the Mode A fitting exclusion interval in time units, and $n_{\mathrm{start}}$ and $n_{\mathrm{hold}}$ represent the scheduled window start and restart hold in nominal steps. The high-order window is opened at a Mode A block boundary once the scheduled start has been reached and a valid Mode A frequency estimate is available. The windows begin at nominal steps 900, 800, and 1000, respectively.

For nominal-step costs $c_A$ and $c_B$, we estimate the time-stepping cost as $N_Ac_A+N_Bc_B$ and the high-order-only cost as $\widehat C_H=8000c_B$. We report the ratio of the estimated high-order-only cost to the cost of the selected run or complete configuration chain. The high-order-only cost was not directly timed for a full $T=80$ run on the reported core. We measure $c_B$ in the high-order window of the same run or chain. For accelerated-only integration, we use $c_B$ from the corresponding reference-informed run. These estimates exclude block-management, diagnostic, projection, and checkpoint overheads, denoted collectively by $C_{\mathrm{overhead}}$, and exclude training.

The selected-run ratio covers the chosen candidate alone. The ratio with configuration includes all three candidate simulations, the pilot, and LLM call latency. It does not add a separate fourth deployment simulation. These are indicative solver-cost comparisons, not measured end-to-end speedups at matched accuracy.

\subsection{Learned corrections at other Reynolds numbers}\label{sec:transfer}

We are interested in applying trained models to flows beyond their training conditions. Recent studies have explored this goal through foundation models that use pretraining and fine-tuning to transfer across physical systems, geometries, and flow conditions~\citep{herde2024poseidon,hao2024dpot,mccabe2024multiple}. As a starting point, we apply the learned corrections to flows at different Reynolds numbers other than their training values, without retraining. For fine-tuning, we will consider this as future work.

\begin{table}[!htbp]
\centering
\caption{Mean velocity error over $t=60$--$80$ for transferred and matched learned corrections. Upper rows use the reference-informed test-case settings in Table~\ref{tab:controller-settings}, with only the learned correction changed. Lower rows use the reference-informed training-case settings at Reynolds numbers without a trained correction. Each entry is one deterministic run.}
\label{tab:transfer}
\small
\begin{tabular}{@{}ccccc@{}}
\toprule
\shortstack{Training\\$Re$} & \shortstack{Test\\$Re$} & $f_A/f_H-1$ & \shortstack{Accelerated only\\$\overline e_u$} & \shortstack{Orchestrated\\$\overline e_u$}\\
\midrule
200 & 200 & $-2.24\%$ & 0.461 & 0.087\\
300 & 200 & $+0.57\%$ & 0.485 & 0.093\\
100 & 200 & $-1.82\%$ & 0.402 & 0.141\\
300 & 300 & $-0.71\%$ & 0.567 & 0.190\\
100 & 300 & $-3.17\%$ & 0.453 & 0.505\\
200 & 300 & $-4.84\%$ & 0.490 & 0.471\\
\midrule
100 & 150 & $-0.91\%$ & 0.350 & 0.165\\
200 & 150 & $-1.66\%$ & 0.386 & 0.104\\
200 & 250 & $-3.58\%$ & 0.448 & 0.169\\
300 & 250 & $+1.23\%$ & 0.466 & 0.127\\
300 & 350 & $-0.96\%$ & 0.506 & 0.463\\
\bottomrule
\end{tabular}
\end{table}

The frequency bias $f_A/f_H-1$ is evaluated from the accelerated-only run with the transferred correction at the test Reynolds number, as shown in Table~\ref{tab:transfer}. The orchestrated runs follow the rule-based execution policy and use one 500-step high-order window over $T=80$, giving $\phi_B=0.0625$. We observed that all runs remain numerically stable in these tests. For tests at $Re=200$ and $300$, we keep the reference-informed settings of the test case and change only the learned correction. At $Re=200$, the corrections trained at $Re=300$ and $100$ give $\overline e_u=0.093$ and $0.141$, compared with $0.087$ for the matched correction. At $Re=300$, the frequency ratios for the corrections trained at $Re=100$ and $200$ imply initial scale adjustments of approximately $3.3\%$ and $5.1\%$. Both exceed the per-update limit $c=0.02$ of the $Re=300$ settings, and the errors remain $0.505$ and $0.471$. Increasing $c$ alone to $0.06$ reduces these errors to $0.250$ and $0.341$. In these runs, 1.4--2.2 cycles of lag have accumulated before the first update.

We then evaluate one Large-2 chain per transferred correction at $Re=300$, following Sec.~\ref{sec:tuning}, with the upper bounds of $c$ and $\delta$ increased to $0.06$ and $0.03$. The pilot uses the first ten time units of the accelerated-only run with that correction. The proposed settings raise $c$ to its upper bound, schedule an earlier high-order window, and increase $\delta$. The $S$-selected candidates give $\overline e_u=0.200$ and $0.222$ for the corrections trained at $Re=100$ and $200$. Settings adjusted using reference-error feedback give $0.200$ and $0.207$, compared with $0.190$ for the reference-informed matched configuration. With one chain per correction, this comparison is preliminary.

At $Re=150$, $250$, and $350$, no correction was trained. Each run uses the reference-informed settings of the training Reynolds number. We recompute the gate thresholds from the accelerated-only run of each pair using the rule of the reference-informed configurations in Appendix~\ref{app:reference-comparison}. Reference errors at these Reynolds numbers are used only for post-run evaluation. We also use the stored reference trajectories as the snapshot bank for the nearest-snapshot gate diagnostic. No gate event occurs in these runs. In four of the five pairs, orchestration reduces $\overline e_u$ by a factor of approximately two to four, to $0.104$--$0.169$.

At $Re=350$, the correction trained at $Re=300$ gives $\overline e_u=0.463$, compared with $0.506$ for accelerated-only integration. The Mode A solution is weakly quasi-periodic, with a non-harmonic lift component of $5.7\%$ of the fundamental, compared with about $0.3\%$ in the other pairs. After a restart from Mode B, the Mode A frequency takes 35-45 time units to settle, compared with about two time units at $Re=300$. The gain estimate therefore samples the restart transient and is negative. It is clipped to $g=0.3$. The controller predicts a lag of approximately $0.55$ cycles and assigns the fitted lag of $0.02$ cycles, defined modulo one cycle, to the $1.02$-cycle branch. The resulting compensation over $t=25$–$77$ targets approximately one cycle of lag. The Mode A frequency does not settle within the fitting exclusion interval in this case. This violates the settling assumption used in the frequency update and gain estimate.

To further test the flow at $Re=350$, we changed the scheduled high-order window start from $1{,}000$ to $1{,}200$ nominal steps, all else being equal. The mean error decreased from $\overline e_u=0.463$ to $0.192$, and the diagnostic score dropped from $S=0.51$ to $0.08$. Upon returning to Mode A, the first fitted Mode A frequency is only $0.15\%$ away from the Mode B target $\hat f_B$, compared to $2.2\%$ in the original run, and all the gain estimates are positive. We checked only these two start times and chose the latter after reviewing the reference error from the original run. This shows that performance at Re=350 is sensitive to the timing of the high-order window, and we will address this in future work.

\section{Conclusions}\label{sec:Conclusion}
We introduced an agentic orchestration of a hybrid physics-ML framework that combines online temporal correction with diagnostic-based LLM tuning for two-dimensional cylinder wakes. A short, high-order interval provides a frequency target for persistent predictor-scale adjustment and temporary lag compensation. The LLMs propose and refine settings between simulations and are not invoked during a simulation. A rule-based policy carries out each candidate, and a fixed diagnostic score is used to select the final configuration.

At $Re=100$, $200$, and $300$, Large-1 reduced the median mean relative velocity errors from 0.383, 0.461, and $0.567$ to $0.042$, $0.089$, and $0.138$, respectively (one high-order interval per selected run). The estimated ratio of high-order-only cost to selected-run cost was $13.7$-$14.0$, and this reduced to $4.5$-$4.6$ when all three candidate simulations, the pilot, and LLM call latency
were included. These are estimates that do not include the stated overheads and training costs. The component comparison at Re=200 and 300 showed that persistent adjustment reduced the frequency mismatch while the accumulated lag remained. Adding temporary lag compensation reduced the velocity error in both configurations. At these Reynolds numbers, Large-1 also gave lower median errors than random search within the tested budget.

We also applied the learned corrections at other Reynolds numbers without retraining. The reference informed controller settings from the training cases reduced error at $Re=150$ and $Re=250$. At Re=350, changing the scheduled high-order window start reduced the mean error from $0.463$ to $0.192$. This result highlights the sensitivity of transfer performance to window timing in this case and is the direction we will take going forward.

Future work will address the adaptive selection of high-order intervals and assess the validity of the corrections under changing flow conditions, different geometries, and three-dimensional flows.

\begin{appendices}

\section{Resolution study for reference data}\label{app:resolution}

We assess the reference resolution at $Re=100$. The polynomial-order sweep uses $P_k/P_{k-1}$ elements at $\Delta t=0.01$, and the timestep sweep uses $P_6/P_5$. Each run starts from a projected reference state and advances for 30 time units, with statistics over the last 28 shedding periods. The Strouhal number is obtained from the three-harmonic lift fit, and drag is evaluated in variational-residual form. Between $P_6/P_5$ and $P_8/P_7$, changes occur only in the last reported digit. Reducing the timestep changes $St$ by $0.24\%$ from $\Delta t=0.01$ to $0.005$ and by $0.06\%$ from $0.005$ to $0.0025$. These checks characterize the specified discrete reference.

\begin{table}[!htbp]
\caption{Resolution study at $Re=100$. The columns give the Strouhal number $St$, mean drag coefficient $\overline C_D$, maximum lift coefficient $C_{L,\max}$, and mean front--back pressure difference $\overline{\Delta p}$ over the last 28 shedding periods. The reference used in the main comparisons is $P_6/P_5$ with $\Delta t=0.005$.}
\label{tab:resolution}
\centering
\begin{tabular}{llcccc}
\hline
pair & $\Delta t$ & $St$ & $\overline{C_D}$ & $C_{L,\max}$ & $\overline{\Delta p}$ \\
\hline
$P_2/P_1$                  & 0.01   & 0.28176 & 2.8146 & 0.568 & 2.135 \\
$P_3/P_2$                  & 0.01   & 0.29378 & 2.9002 & 0.764 & 2.145 \\
$P_4/P_3$                  & 0.01   & 0.29428 & 2.8997 & 0.762 & 2.157 \\
$P_6/P_5$                  & 0.01   & 0.29432 & 2.8998 & 0.762 & 2.161 \\
$P_8/P_7$                  & 0.01   & 0.29432 & 2.8998 & 0.763 & 2.162 \\
$P_6/P_5$                  & 0.02   & 0.29161 & 2.9002 & 0.757 & 2.162 \\
$P_6/P_5$                  & 0.005  & 0.29502 & 2.8997 & 0.763 & 2.161 \\
$P_6/P_5$                  & 0.0025 & 0.29519 & 2.8996 & 0.763 & 2.161 \\
$P_6/P_5$, curved cylinder & 0.01   & 0.29378 & 2.9127 & 0.768 & 2.161 \\
\hline
\end{tabular}
\end{table}

\FloatBarrier
\section{Reference-informed configurations, target accuracy, and evaluation targets}\label{app:reference-comparison}

\subsection{Reference-informed configurations}

Table~\ref{tab:controller-settings} gives the reference-informed settings used in the comparisons in Sec.~\ref{sec:transfer} and this appendix, including the target-timestep experiment. The $Re=100$ setting was selected during method development. For $Re=200$ and $300$, we evaluated eight candidates in total, five at $Re=200$ and three at $Re=300$. The reported setting in each case has the lowest mean error over $t=60$--$80$ among the evaluated candidates. At $Re=300$, two of the three candidates differ only in the scheduled window start and produce identical trajectories, since the window opens only after the Mode A frequency estimate becomes valid. We executed each candidate simulation with the rule-based policy in Sec.~\ref{sec:diagnostics}, without online LLM action selection. These configurations provide additional comparisons and are not claimed to be optimal.

The five temporal-correction settings of these configurations lie within the ranges in Table~\ref{tab:search-ranges}. Their gate thresholds do not use the multiplier $k$. Seven development thresholds were rescaled with the pilot maxima of each case, giving thresholds between $1.45$ and $15.7$ times the pilot maxima, depending on the diagnostic. The fixed-setting runs in Sec.~\ref{sec:transfer} use the same rule. These runs used the stored target-case trajectory as the snapshot bank for the nearest-snapshot diagnostic, and no gate event occurred. For the nine matched configurations, this diagnostic also remains below its threshold at every step when the training snapshots are used, leaving their execution unchanged.

\begin{table}[!htbp]
\centering
\caption{Reference-informed selected configurations. These settings provide an additional comparison and are not assumed to be optimal. The realized window is an execution outcome.}
\label{tab:controller-settings}
\small
\begin{tabular}{lccc}
\hline
Quantity & $Re=100$ & $Re=200$ & $Re=300$\\
\hline
Gate thresholds & \multicolumn{3}{c}{rescaled development thresholds}\\
Scheduled window start (step) & 1,000 & 400 & 1,000\\
Realized window (steps) & 1,200--1,700 & 500--1,000 & 1,000--1,500\\
Mode A fitting exclusion (time units) & 8 & 1 & 6\\
Hold after restart (steps) & 1,000 & 350 & 350\\
Relative scale-change limit $c$ & 0.02 & 0.04 & 0.02\\
Temporary relative-frequency limit $\delta$ & 0.002 & 0.015 & 0.015\\
High-order fraction $\phi_B$ & 0.0625 & 0.0625 & 0.0625\\
Mean error $\overline e_u$, $t=60$--$80$ & 0.041 & 0.087 & 0.190\\
\hline
\end{tabular}
\end{table}

The reference-informed configurations give mean velocity errors of $0.041$, $0.087$, and $0.190$ at $Re=100$, $200$, and $300$. Their estimated selected-run cost ratios are $13.6$, $13.9$, and $14.0$, using the cost definition and exclusions in Sec.~\ref{sec:cost}. The search and selection procedures differ from diagnostic-based tuning, so this comparison does not isolate the effect of reference-error access.

\subsection{Target-frequency accuracy}\label{sec:modeBdt}

\begin{figure}[!htbp]
\centering
\includegraphics[width=0.9\linewidth]{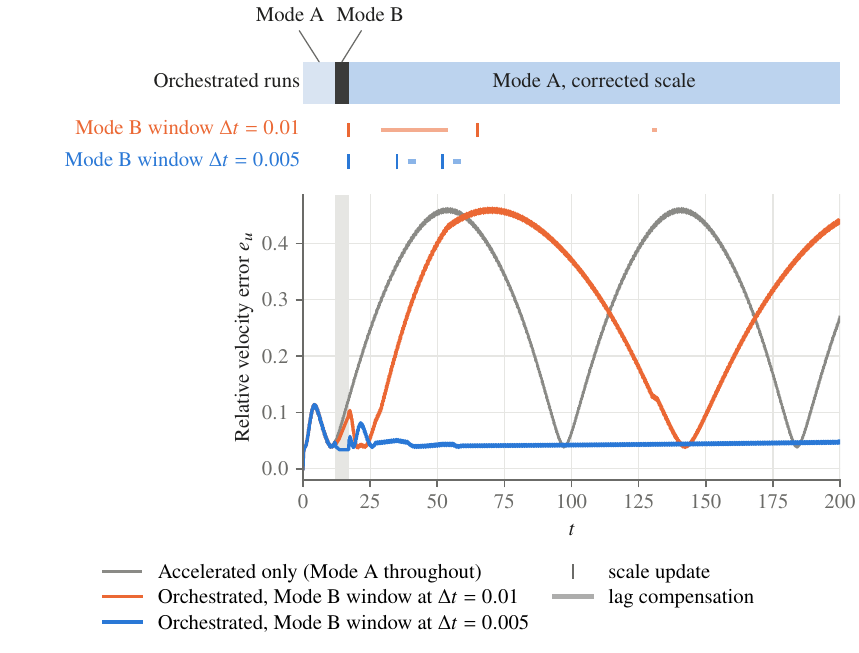}
\caption{Reference-informed target-timestep comparison at $Re=100$.
Mode A uses nominal timestep $0.01$ and the stored reference
uses $0.005$. The strip identifies the single high-order
window, scale updates, and lag-compensation intervals.
The high-order fraction is $\phi_B=0.025$ over $T=200$.}
\label{fig:modeBdt}
\end{figure}

Fig.~\ref{fig:modeBdt} compares two Mode B timestep choices at $Re=100$, using the reference-informed settings in Table~\ref{tab:controller-settings}. With a Mode B timestep of $0.01$, the fitted target $\hat f_B=2.94314$ is approximately $0.24\%$ below $f_H=2.95015$, and the corrected mean error over $t=60$--$80$ is $0.455$. With two substeps of $0.005$, $\hat f_B=2.95007$ differs from $f_H$ by approximately $-0.003\%$, and the corrected error is $0.041$. The corresponding errors over $t=180$--$200$ are $0.400$ and $0.046$. Accelerated-only integration has mean error $0.383$ over $t=60$--$80$.

We also assess the frequency-bias contribution to the target phase, $(\hat f_B-f_H)(t-t_0)$, in cycles. In the selected $T=80$ runs using two Mode B substeps, the relative target-frequency discrepancy $|\hat f_B-f_H|/f_H$ is at most $0.003\%$, corresponding to at most $0.007$ cycles over $T=80$. For the $Re=100$ comparison with Mode B timestep $0.01$, the fitted frequency difference contributes approximately $-1.4$ cycles over $T=200$. With two substeps of $0.005$, the corresponding contribution is approximately $-0.016$ cycles. These estimates account only for frequency bias and do not include initial phase error or transient effects. They are not bounds on the velocity error.

This experiment shows sensitivity to the online frequency target. The orchestration settings used here, including the timing of the short high-order window and the bounds on the scale adjustments, are reference-informed.

\subsection{Evaluation targets}

For the evaluation in Table~\ref{tab:reasoning}, a chain reaches the target when its selected candidate satisfies
\begin{equation}
\overline e_u\leq1.1\,\overline e_{u,\mathrm{RI}},
\label{eq:tuning-target}
\end{equation}
where $\overline e_{u,\mathrm{RI}}$ is the reference-informed error. This target is not supplied to the diagnostic-based searches and is not a stopping condition. Table~\ref{tab:reasoning} reports the target-based evaluation alongside the final errors.

\begin{table}[!htbp]
\centering
\caption{Evaluation of configuration chains against a reference-informed error target. Reached gives the number of chains whose selected candidate satisfies the evaluation target. Runs gives the number of candidates evaluated when the selected configuration first satisfies that target. Final error is the median [range] after three candidates. There are four chains per method and case, except Small-1 with two.}
\label{tab:reasoning}
\footnotesize\setlength{\tabcolsep}{4pt}
\begin{tabular}{lcccccc}
\toprule
& \multicolumn{3}{c}{$Re=200$} & \multicolumn{3}{c}{$Re=300$}\\
Method & Reached & Runs & Final $\overline{e}_u$ & Reached & Runs & Final $\overline{e}_u$\\
\midrule
Reference-informed & -- & -- & 0.087 & -- & -- & 0.190\\
Large-1 & 3/4 & 3, 2, --, 3 & 0.089 [0.088--0.261] & 3/4 & 1, 1, --, 1 & 0.138 [0.133--0.219]\\
Mid-1 & 3/4 & --, 3, 3, 3 & 0.089 [0.088--0.228] & 4/4 & 2, 3, 2, 2 & 0.171 [0.146--0.186]\\
Large-2 & 4/4 & 2, 2, 2, 2 & 0.089 [0.089--0.095] & 4/4 & 1, 1, 1, 1 & 0.204 [0.204--0.207]\\
Mid-2 & 2/4 & 2, --, 2, -- & 0.095 [0.089--0.360] & 4/4 & 1, 1, 1, 1 & 0.204 [0.204--0.206]\\
Random search & 0/4 & --, --, --, -- & 0.176 [0.110--0.199] & 2/4 & 2, --, 1, -- & 0.236 [0.207--0.348]\\
Small-1, no reasoning & 0/2 & --, -- & 0.580 [0.550--0.610] & 1/2 & --, 3 & 0.406 [0.162--0.650]\\
\bottomrule
\end{tabular}
\end{table}

The four main reasoning-enabled models satisfy the evaluation target in 27 of 32 chains, compared with two of eight for random search and one of four for Small-1 without reasoning. The 32 chains comprise four models, two target Reynolds numbers, and four chains per model and case. They are not 32 independent flow problems. The separate Large-3 comparison reaches the target in all four chains. The four additional $Re=100$ Large-1 chains all satisfy the approximately $0.045$ target, three of them with their initial proposals. Neither additional study is included in the 32-chain total.

In earlier runs, these studies used the stored target-case trajectory as the snapshot bank and, for the main study, direct provider interfaces. The target was reached in 29 of 32 chains, with Large-1 medians of $0.089$ and $0.178$ at $Re=200$ and $300$. The earlier Large-3 study reached the target in three of four chains. LLM sampling and the interface also differ between the two sets of runs, so we do not attribute changes in the results to the snapshot bank. Repeating random search with the same seeds gives unchanged results. The results reported for these tuning studies use the repeated runs.

\section{LLM models, access, and prompt information}\label{app:models}

Table~\ref{tab:models} records the models and settings used in the diagnostic-based tuning experiments. Institutional access through Argo incurred no per-call charge to the authors, so we report tuning latency and candidate budgets. For Large-3 and the Claude models, we include the response schema in the prompt, since the interface does not enforce it. The remaining task instructions are shared across models in the main $Re=200$ and $300$ comparison.

\begin{table}[!htbp]
\centering
\caption{Models and reported API settings. Labels indicate relative size within each model family. The main tuning study uses Large-1, Mid-1, Large-2, and Mid-2 with reasoning enabled.}
\label{tab:models}
\small
\begin{tabular}{@{}lll@{}}
\toprule
Label & Model (API identifier) & Reasoning\\
\midrule
Large-1 & Claude Opus 5.5 (\texttt{claude-opus-5-5}) & adaptive, high\\
Mid-1 & Claude Sonnet 5.5 (\texttt{claude-sonnet-5-5}) & adaptive, high\\
Small-1 & Claude Haiku 5.5 (\texttt{claude-haiku-5-5}) & disabled, low effort\\
Large-2 & GPT-6 Astra (\texttt{gpt-6-astra}) & high effort\\
Mid-2 & GPT-6.1 Sol (\texttt{gpt-6.1-sol}) & high effort\\
Large-3 & Gemini 4 Argon (\texttt{gemini-4-argon}) & medium effort\\
\bottomrule
\end{tabular}
\end{table}

We checked the prompt records for 108 calls at $Re=200$ and $300$, comprising 96 calls for the four main models and 12 for Small-1. The system prompt was reconstructed from the prompt-generation code, and its SHA-256 hash matched all 108 recorded hashes. For the Claude models, the recorded hash excludes the appended response schema. The user messages were read from the recorded chains. The 12 configuration calls for the four $Re=100$ Large-1 chains were examined separately. The Large-3 study and the six configuration calls for the transfer tests in Sec.~\ref{sec:transfer} are not included in these checks.

In these 108 calls, the shared system prompt provides five $Re=100$ settings: gate multiplier $k\approx3$--$4$, fitting exclusion of $8$ time units, scheduled window start at $1{,}000$ steps, restart hold of $1{,}000$ steps, and $\delta=0.002$. The archived prompt also supplied a Mode A frequency discrepancy of $-0.13\%$. This differs from the $-0.39\%$ measured for the accelerated-only baseline in Table~\ref{tab:frequencies}. We could not verify the source run or calculation for this prompt value. We report this value to document the information supplied to the tuning models.

The $Re=100$ prior does not supply the scale limit $c$, the realized high-order window, the values of $f_H$ or $f_A$, flow fields, lift histories, or velocity errors. The prompt describes the target case as an unseen Reynolds number without an available reference solution. This statement concerns the information available to the tuning loop. Reference errors from $Re=200$ and $300$ were used in the preliminary score comparison described in Sec.~\ref{sec:diagnostics}.

The first user message supplies target-case pilot statistics over $t\leq10$, including the maxima and medians of the seven gate diagnostics, frequency fits with exclusion times from $0.5$ to $7$, and fits over moving windows of two time units. The search ranges and high-order window length are also supplied. The revision messages retain this information and add previous candidate settings and diagnostics, including $S$, fitted frequencies, predictor scale, lag estimates, compensation, gain, Mode B usage, and gate maxima. The separate components of $S$ are omitted for Small-1.

For the four $Re=100$ Large-1 chains, the system prompts omit the supplied $Re=100$ settings and the frequency discrepancy of $-0.13\%$. The user messages contain the pilot and candidate diagnostics described above, including the target frequency from each candidate's online Mode B interval. The stored reference frequency and errors are not supplied to the tuning loop. The snapshot bank consists of the training snapshots. The fixed score $S$ selects the final candidate in each chain, with the earlier candidate retained when scores are equal.

\FloatBarrier
\end{appendices}

\section*{Acknowledgments}
This work was supported by the Argonne Leadership Computing Facility (ALCF) Postdoctoral Fellowship and by the U.S. Department of Energy, Office of Science, Advanced Scientific Computing Research (ASCR), Applied Mathematics program through Competitive Portfolios, PIONEER: Program for Intelligent Optimization for Next-generation Experiments, Exploration, and Research; and the Scientific Discovery through Advanced Computing (SciDAC) FASTMath Institute programs under Contract DE-AC02-06CH11357. This work was supported in part by the Laboratory Directed Research and Development (LDRD) Seed program at Argonne National Laboratory under Project No. 2026-0374. The associated LDRD Seed proposal was submitted on February 9, 2026. This research used ALCF resources and the Argo service at Argonne National Laboratory. J. Jung and R. Balin acknowledge support from the Office of Science under the same contract. We also thank Dr.~Bethany Lusch for her AI/ML feedback on this work.

\bibliographystyle{plainnat}
\bibliography{references}

@article{bar2019learning,
  title          = {Learning data-driven discretizations for partial differential equations},
  author         = {Bar-Sinai, Yohai and Hoyer, Stephan and Hickey, Jason and Brenner, Michael P},
  journal        = {Proceedings of the National Academy of Sciences},
  volume         = {116},
  number         = {31},
  pages          = {15344--15349},
  year           = {2019},
  publisher      = {National Academy of Sciences},
  doi            = {10.1073/pnas.1814058116},
}

@article{kochkov2021machine,
  title          = {Machine learning--accelerated computational fluid dynamics},
  author         = {Kochkov, Dmitrii and Smith, Jamie A. and Alieva, Ayya and Wang, Qing and Brenner, Michael P. and Hoyer, Stephan},
  journal        = {Proceedings of the National Academy of Sciences},
  volume         = {118},
  number         = {21},
  year           = {2021},
  doi            = {10.1073/pnas.2101784118},
  publisher      = {National Academy of Sciences},
  pages            = {e2101784118},
}

@inproceedings{um2020solver,
  title          = {Solver-in-the-Loop: Learning from Differentiable Physics to Interact with Iterative {PDE}-Solvers},
  author         = {Um, Kiwon and Brand, Robert and Fei, Yun (Raymond) and Holl, Philipp and Thuerey, Nils},
  booktitle      = {Advances in Neural Information Processing Systems},
  volume         = {33},
  pages          = {6111--6122},
  year           = {2020},
  publisher      = {Curran Associates, Inc.},
  url            = {https://proceedings.neurips.cc/paper_files/paper/2020/hash/43e4e6a6f341e00671e123714de019a8-Abstract.html},
  editor         = {Larochelle, H. and Ranzato, M. and Hadsell, R. and Balcan, M. F. and Lin, H.},
  address        = {Red Hook, NY},
}

@inproceedings{stachenfeld2021learned,
  title          = {Learned Coarse Models for Efficient Turbulence Simulation},
  author         = {Stachenfeld, Kimberly and Fielding, Drummond B. and Kochkov, Dmitrii and Cranmer, Miles and Pfaff, Tobias and Godwin, Jonathan and Cui, Can and Ho, Shirley and Battaglia, Peter and Sanchez-Gonzalez, Alvaro},
  booktitle      = {International Conference on Learning Representations},
  year           = {2022},
  url            = {https://openreview.net/forum?id=msRBojTz-Nh},
}

@article{peherstorfer2018survey,
  title          = {Survey of multifidelity methods in uncertainty propagation, inference, and optimization},
  author         = {Peherstorfer, Benjamin and Willcox, Karen and Gunzburger, Max},
  journal        = {SIAM Review},
  volume         = {60},
  number         = {3},
  pages          = {550--591},
  year           = {2018},
  publisher      = {SIAM},
  doi            = {10.1137/16M1082469},
}

@article{kicic2023adaptive,
  author         = {Ki{\v{c}}i{\'c}, Ivica and Vlachas, Pantelis R. and Arampatzis, Georgios and Chatzimanolakis, Michail and Guibas, Leonidas and Koumoutsakos, Petros},
  title          = {Adaptive learning of effective dynamics for online modeling of complex systems},
  journal        = {Computer Methods in Applied Mechanics and Engineering},
  volume         = {415},
  year           = {2023},
  doi            = {10.1016/j.cma.2023.116204},
  pages            = {116204},
}

@article{sengupta2018timescaling,
  author         = {Sengupta, Tapan K. and Lestandi, Lucas and Haider, S. I. and Gullapalli, Atchyut and Aza{\"i}ez, Mejdi},
  title          = {Reduced order model of flows by time-scaling interpolation of {DNS} data},
  journal        = {Advanced Modeling and Simulation in Engineering Sciences},
  volume         = {5},
  year           = {2018},
  doi            = {10.1186/s40323-018-0119-2},
  pages            = {26},
}

@article{schick2014newton,
  author         = {Schick, Michael and Heuveline, Vincent and Le Ma{\^i}tre, Olivier P.},
  title          = {A {Newton}--{Galerkin} Method for Fluid Flow Exhibiting Uncertain Periodic Dynamics},
  journal        = {SIAM/ASA Journal on Uncertainty Quantification},
  volume         = {2},
  number         = {1},
  pages          = {153--173},
  year           = {2014},
  doi            = {10.1137/130908919},
}

@article{bonnaire2021asynchronous,
  author         = {Bonnaire, P. and Pettersson, P. and Silva, C. F.},
  title          = {Intrusive generalized polynomial chaos with asynchronous time integration for the solution of the unsteady {Navier--Stokes} equations},
  journal        = {Computers \& Fluids},
  volume         = {223},
  year           = {2021},
  doi            = {10.1016/j.compfluid.2021.104952},
  pages            = {104952},
}

@article{ariel2016parareal,
  author         = {Ariel, Gil and Kim, Seong Jun and Tsai, Richard},
  title          = {Parareal Multiscale Methods for Highly Oscillatory Dynamical Systems},
  journal        = {SIAM Journal on Scientific Computing},
  volume         = {38},
  number         = {6},
  pages          = {A3540--A3564},
  year           = {2016},
  doi            = {10.1137/15M1011044},
}

@misc{samanta2026phase,
  author         = {Samanta, Suvam and Behera, Sachidananda},
  title          = {Autoregressive rollout error in latent-space reduced-order models of bluff-body wakes is accumulated phase drift},
  year           = {2026},
  month          = aug,
  howpublished   = {arXiv preprint arXiv:2608.07189},
  eprint         = {2608.07189},
  archiveprefix  = {arXiv},
  url            = {https://arxiv.org/abs/2608.07189},
}

@misc{hu2026steering,
  author         = {Hu, Y. and Glatt, R. and Liu, S.},
  title          = {Sparse Autoencoders as a Steering Basis for Phase Synchronization in Graph-Based {CFD} Surrogates},
  year           = {2026},
  eprint         = {2604.04946},
  archiveprefix  = {arXiv},
  howpublished   = {arXiv preprint arXiv:2604.04946},
  doi            = {10.48550/arXiv.2604.04946},
}

@article{kang2023subgridnode,
  title          = {Learning subgrid-scale models with neural ordinary differential equations},
  volume         = {261},
  doi            = {10.1016/j.compfluid.2023.105919},
  journal        = {Computers \& Fluids},
  author         = {Kang, Shinhoo and Constantinescu, Emil M.},
  year           = {2023},
  pages            = {105919},
}

@misc{kang2025differentiabledg,
  author         = {Kang, Shinhoo and Constantinescu, Emil M.},
  title          = {Differentiable {DG} with Neural Operator Source Term Correction},
  year           = {2025},
  howpublished   = {arXiv preprint arXiv:2310.18897v4},
  eprint         = {2310.18897v4},
  archiveprefix  = {arXiv},
  primaryclass   = {physics.flu-dyn},
  doi            = {10.48550/arXiv.2310.18897},
  url            = {https://arxiv.org/abs/2310.18897v4},
  month          = sep,
}

@misc{jung2026learning,
  title          = {Learning Differentiable Weak-Form Corrections to Accelerate Finite Element Simulations},
  author         = {Jung, Junoh and Constantinescu, Emil},
  year           = {2026},
  month          = jan,
  howpublished   = {arXiv preprint arXiv:2601.20019},
  eprint         = {2601.20019},
  archiveprefix  = {arXiv},
  primaryclass   = {physics.flu-dyn},
  doi            = {10.48550/arXiv.2601.20019},
  url            = {https://arxiv.org/abs/2601.20019},
}

@manual{FiredrakeUserManual,
  title          = {Firedrake User Manual},
  author         = {David A. Ham and Paul H. J. Kelly and Lawrence Mitchell and Colin J. Cotter and Robert C. Kirby and Koki Sagiyama and Nacime Bouziani and Sophia Vorderwuelbecke and Thomas J. Gregory and Jack Betteridge and Daniel R. Shapero and Reuben W. Nixon-Hill and Connor J. Ward and Patrick E. Farrell and Pablo D. Brubeck and India Marsden and Thomas H. Gibson and Mikl{\'o}s Homolya and Tianjiao Sun and Andrew T. T. McRae and Fabio Luporini and Alastair Gregory and Michael Lange and Simon W. Funke and Florian Rathgeber and Gheorghe-Teodor Bercea and Graham R. Markall},
  organization   = {Imperial College London and University of Oxford and Baylor University and University of Washington},
  edition        = {1},
  year           = {2023},
  month          = may,
  doi            = {10.25561/104839},
}

@article{Fischer2022NekRS,
  author         = {Fischer, Paul and
             Kerkemeier, Stefan and
             Min, Misun and
             Lan, Yu-Hsiang and
             Phillips, Malachi and
             Rathnayake, Thilina and
             Merzari, Elia and
             Tomboulides, Ananias and
             Karakus, Ali and
             Chalmers, Noel and
             Warburton, Tim},
  title          = {{NekRS}, a {GPU}-accelerated spectral element {Navier--Stokes} solver},
  journal        = {Parallel Computing},
  volume         = {114},
  year           = {2022},
  doi            = {10.1016/j.parco.2022.102982},
  pages            = {102982},
}

@misc{jung2026hybrid,
  author         = {Jung, Junoh and
               Constantinescu, Emil and
               Balin, Riccardo and
               Lusch, Bethany},
  title          = {A Hybrid Physics--Machine-Learning Framework for Enhancing
               Coarse-Grid Spectral Element Simulations for Large-Scale Computing},
  booktitle      = {{AIAA AVIATION} 2026 Forum},
  year           = {2026},
  publisher      = {American Institute of Aeronautics and Astronautics},
  doi            = {10.2514/6.2026-4474},
  howpublished   = {{AIAA} Paper 2026-4474},
}

@misc{jung2026diffnekrs,
  author         = {Jung, Junoh and
                   Balin, Riccardo and
                   Lusch, Bethany and
                   Constantinescu, Emil},
  title          = {{Diff-NekRS}: A Scalable Differentiable Framework for
                   Multi-Timestep Solver-in-the-Loop Training},
  year           = {2026},
  month          = sep,
  howpublished   = {arXiv preprint arXiv:2609.23208},
  eprint         = {2609.23208},
  archiveprefix  = {arXiv},
  doi            = {10.48550/arXiv.2609.23208},
  url            = {https://arxiv.org/abs/2609.23208},
}

@article{jung2027pibsr,
  author         = {Jung, Junoh and
             Lenz, David and
             Constantinescu, Emil and
             Peterka, Tom},
  title          = {A physics-informed {B}-spline reconstruction of flow data},
  journal        = {Computer Methods in Applied Mechanics and Engineering},
  year           = {2027},
  volume         = {463, Part B},
  doi            = {10.1016/j.cma.2026.119436},
  pages            = {119436},
}

@incollection{hirschel_benchmark_1996,
  address        = {Wiesbaden},
  title          = {Benchmark {Computations} of {Laminar} {Flow} {Around} a {Cylinder}},
  volume         = {52},
  booktitle      = {Flow {Simulation} with {High}-{Performance} {Computers} {II}},
  publisher      = {Vieweg+Teubner Verlag},
  author         = {Sch{\"a}fer, M. and Turek, S. and Durst, F. and Krause, E. and Rannacher, R.},
  editor         = {Hirschel, Ernst Heinrich},
  year           = {1996},
  doi            = {10.1007/978-3-322-89849-4_39},
  pages          = {547--566},
  series         = {Notes on Numerical Fluid Mechanics},
}

@article{noack2003hierarchy,
  author         = {Noack, Bernd R. and Afanasiev, Konstantin and
             Morzy{\'n}ski, Marek and Tadmor, Gilead and Thiele, Frank},
  title          = {A hierarchy of low-dimensional models for the
             transient and post-transient cylinder wake},
  journal        = {Journal of Fluid Mechanics},
  volume         = {497},
  pages          = {335--363},
  year           = {2003},
  doi            = {10.1017/S0022112003006694},
}

@article{ramos2006multiharmonic,
  author         = {Ramos, Pedro M. and
             {da Silva}, Manuel Fonseca and
             Martins, Ra{\'u}l Carneiro and
             {Cruz Serra}, Ant{\'o}nio M.},
  title          = {Simulation and Experimental Results of Multiharmonic
             Least-Squares Fitting Algorithms Applied to Periodic Signals},
  journal        = {IEEE Transactions on Instrumentation and Measurement},
  year           = {2006},
  volume         = {55},
  number         = {2},
  pages          = {646--651},
  doi            = {10.1109/TIM.2006.864260},
}

@inproceedings{herde2024poseidon,
  author = {Herde, Maximilian and Raoni\'{c}, Bogdan and Rohner, Tobias and K\"{a}ppeli, Roger and Molinaro, Roberto and de B\'{e}zenac, Emmanuel and Mishra, Siddhartha},
  booktitle = {Advances in Neural Information Processing Systems},
  doi = {10.52202/079017-2311},
  editor = {A. Globerson and L. Mackey and D. Belgrave and A. Fan and U. Paquet and J. Tomczak and C. Zhang},
  pages = {72525--72624},
  publisher = {Curran Associates, Inc.},
  title = {{Poseidon}: Efficient Foundation Models for {PDEs}},
  url = {https://proceedings.neurips.cc/paper_files/paper/2024/file/84e1b1ec17bb11c57234e96433022a9a-Paper-Conference.pdf},
  volume = {37},
  year = {2024}
}

@inproceedings{hao2024dpot,
  title = {{DPOT}: Auto-Regressive Denoising Operator Transformer for Large-Scale {PDE} Pre-Training},
  author = {Hao, Zhongkai and Su, Chang and Liu, Songming and Berner, Julius and Ying, Chengyang and Su, Hang and Anandkumar, Anima and Song, Jian and Zhu, Jun},
  booktitle = {Proceedings of the 41st International Conference on Machine Learning},
  pages = {17616--17635},
  year = {2024},
  editor = {Salakhutdinov, Ruslan and Kolter, Zico and Heller, Katherine and Weller, Adrian and Oliver, Nuria and Scarlett, Jonathan and Berkenkamp, Felix},
  volume = {235},
  series = {Proceedings of Machine Learning Research},
  month = {21--27 Jul},
  publisher = {PMLR},
  url = {https://proceedings.mlr.press/v235/hao24d.html}
}

@inproceedings{mccabe2024multiple,
  author = {McCabe, Michael and R\'{e}galdo-Saint Blancard, Bruno and Parker, Liam and Ohana, Ruben and Cranmer, Miles and Bietti, Alberto and Eickenberg, Michael and Golkar, Siavash and Krawezik, Geraud and Lanusse, Francois and Pettee, Mariel and Tesileanu, Tiberiu and Cho, Kyunghyun and Ho, Shirley},
  booktitle = {Advances in Neural Information Processing Systems},
  doi = {10.52202/079017-3791},
  editor = {A. Globerson and L. Mackey and D. Belgrave and A. Fan and U. Paquet and J. Tomczak and C. Zhang},
  pages = {119301--119335},
  publisher = {Curran Associates, Inc.},
  title = {Multiple Physics Pretraining for Spatiotemporal Surrogate Models},
  url = {https://proceedings.neurips.cc/paper_files/paper/2024/file/d7cb9db5ade2db7814fbd01ee59f4c7b-Paper-Conference.pdf},
  volume = {37},
  year = {2024}
}

\end{document}